\documentclass[conference]{IEEEtran}
\IEEEoverridecommandlockouts
\PassOptionsToPackage{hidelinks}{hyperref}

\usepackage{amsmath,amssymb,amsfonts}
\usepackage{algorithmic}
\usepackage{graphicx}
\usepackage{textcomp}
\usepackage[table]{xcolor}
\usepackage{multirow}
\usepackage{subcaption}
\usepackage{orcidlink}
\usepackage{array}
\usepackage{makecell}

\usepackage{hyperref}

\usepackage[backend=biber, maxnames=1, minnames=1,
  sorting=none, giveninits=true,
  doi=false,
  url=false,
  isbn=false,
  eprint=false]{biblatex}

\AtEveryBibitem{\clearfield{note}}
\AtEveryBibitem{\clearfield{eventtitle}\clearfield{eventdate}\clearfield{venue}}
\renewcommand{\arraystretch}{1.4}
\hypersetup{
    colorlinks=false,
    pdfborder={0 0 0}
}
\def\BibTeX{{\rm B\kern-.05em{\sc i\kern-.025em b}\kern-.08em
    T\kern-.1667em\lower.7ex\hbox{E}\kern-.125emX}}
\DeclareUnicodeCharacter{03BC}{\ensuremath{\mu}}
\DeclareUnicodeCharacter{00B5}{\ensuremath{\mu}}

\begin{document}

\title{
Reconfigurable Keccak Implementation in 65nm for Post-Quantum Applications
\thanks{© 2026 IEEE. Personal use of this material is permitted. Permission from IEEE must be obtained for all other uses, in any current or future media, including reprinting/republishing this material for advertising or promotional purposes, creating new collective works, for resale or redistribution to servers or lists, or reuse of any copyrighted component of this work in other works.}
}


    \author{\IEEEauthorblockN{Vishnu Padmakumar\, \orcidlink{0009-0000-0552-6499}, Abhinava De\, \orcidlink{0009-0009-7086-7180}, Debayan Das\,
    \orcidlink{0000-0003-1843-0124}}
\IEEEauthorblockA{
\textit{Department of Electronic Systems Engineering}, Indian Institute of Science, Bengaluru, India \\
vishnu.padmakumar@fsid-iisc.in, \{abhinavade, debayandas\}@iisc.ac.in
}
}


\maketitle

\begin{abstract}



As Post-Quantum Cryptography (PQC) is now being widely deployed to counter quantum threats, its computational complexity poses significant challenges for efficient hardware implementation, especially for resource-constrained edge platforms. Cryptographic hashing, particularly SHA-3 and SHAKE, based on the Keccak-f[1600] permutation, is a key component of most PQC schemes and contributes significantly to area, power consumption, and execution cycles.
To address this bottleneck, we propose a high-performance and resource-efficient ASIC hash accelerator with integrated padding logic and input/output alignment units. In particular, this work presents the first ASIC-oriented PQC-aware reconfigurable Keccak architecture with integrated padding and efficient multi-squeeze state reuse, tailored for post-quantum workloads. A configurable multi-core Keccak-f permutation architecture is employed to analyze performance–area trade-offs. Four design variants are investigated: a 24-cycle single-permutation core, a 12-cycle dual-permutation sequential architecture, and 8-cycle and 6-cycle configurations employing three and four sequential permutation blocks, respectively.
The proposed designs were synthesized in 65nm CMOS technology and demonstrate a high operating frequency ranging from 414.2\,MHz to 556.5\,MHz while occupying a compact silicon area between 0.0488\,mm$^2$ and 0.1007\,mm$^2$ across different hardware configurations. Furthermore, the architecture achieves significant performance improvements over software implementations, providing a minimum speed-up of 25.71$\times$ and up to 59.54$\times$ in the best-performing configuration.

\end{abstract}


\section{Introduction} \label{sec I}
Existing public-key cryptography protocols are considered secure merely because the underlying computational challenges are believed to be practically unsolvable on classical computers. However, as quantum computers take shape, the future of communication using these protocols will be in severe jeopardy. A widely deployed public-key cryptographic algorithm, the Rivest-Shamir-Adleman (RSA) algorithm, is based on the difficulty of factoring large composite numbers into their prime components \cite{rsa}. Although unattainable by a classical computer, a quantum computer is expected to potentially undermine such cryptographic systems using Shor’s algorithm \cite{Shor_algo}. The two hardest assumptions, factoring large prime numbers and computing discrete logs, are expected to emerge as false with a quantum computer, thus inspiring NIST to call for new quantum-secure cryptographic standards. After three rounds of the NIST PQC competition, Kyber has been standardized as the Key Encapsulation Mechanism (KEM) \cite{fips203}, and Dilithium \cite{fips204} and SPHINCS+ \cite{fips205} as Digital Signature Algorithms, thereby inspiring the widespread deployment of these standards across servers and embedded systems.

\begin{figure}[t]
    \centering
    
    \begin{subfigure}[t]{0.49\linewidth}
        \centering
        \includegraphics[width=\linewidth, height=2.5cm]{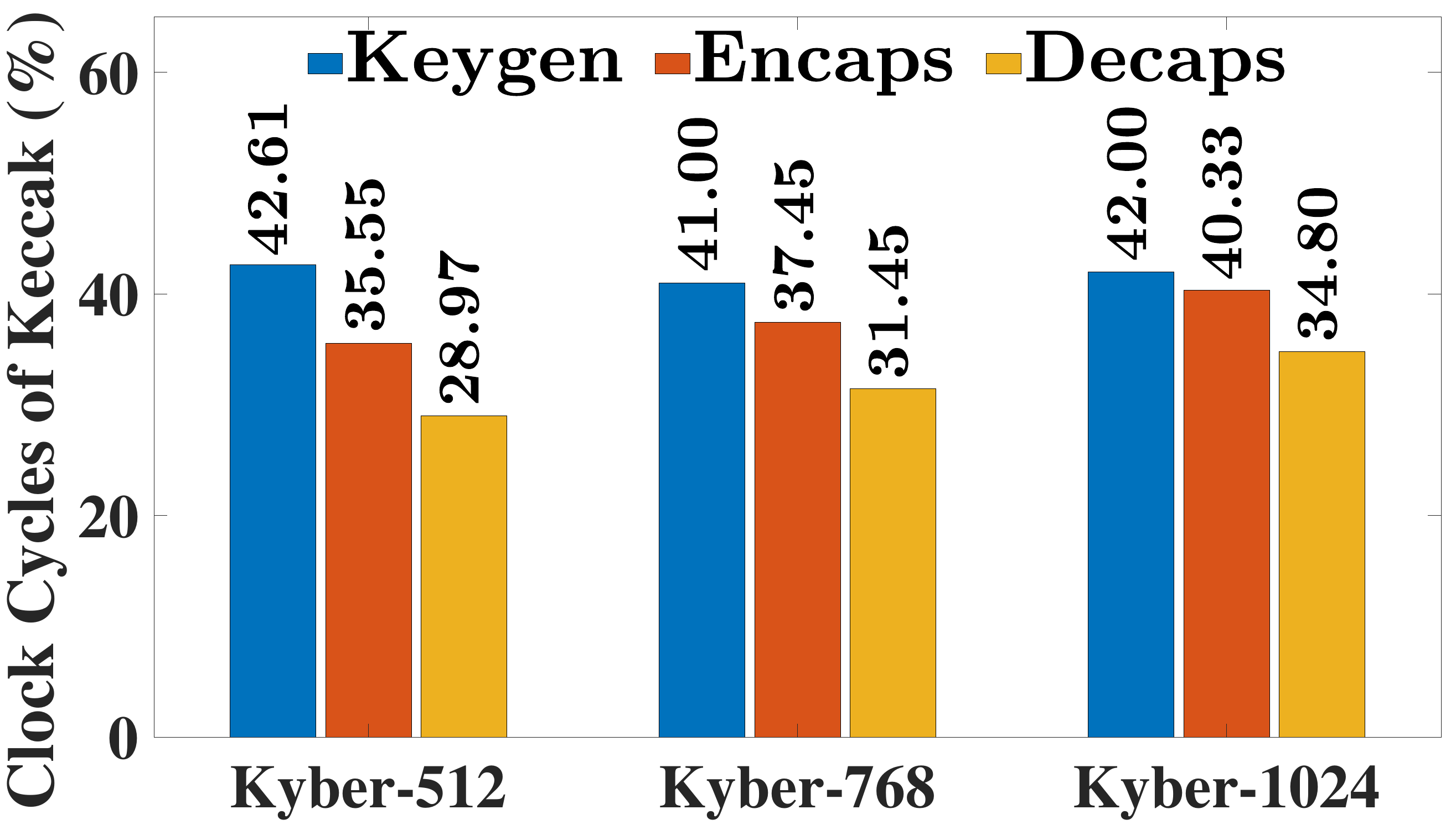}
        \caption{Kyber Profiling Data}
        \label{fig:kyber}
    \end{subfigure}
    \hfill
    \begin{subfigure}[t]{0.49\linewidth}
        \centering
        \includegraphics[width=\linewidth, height=71pt]{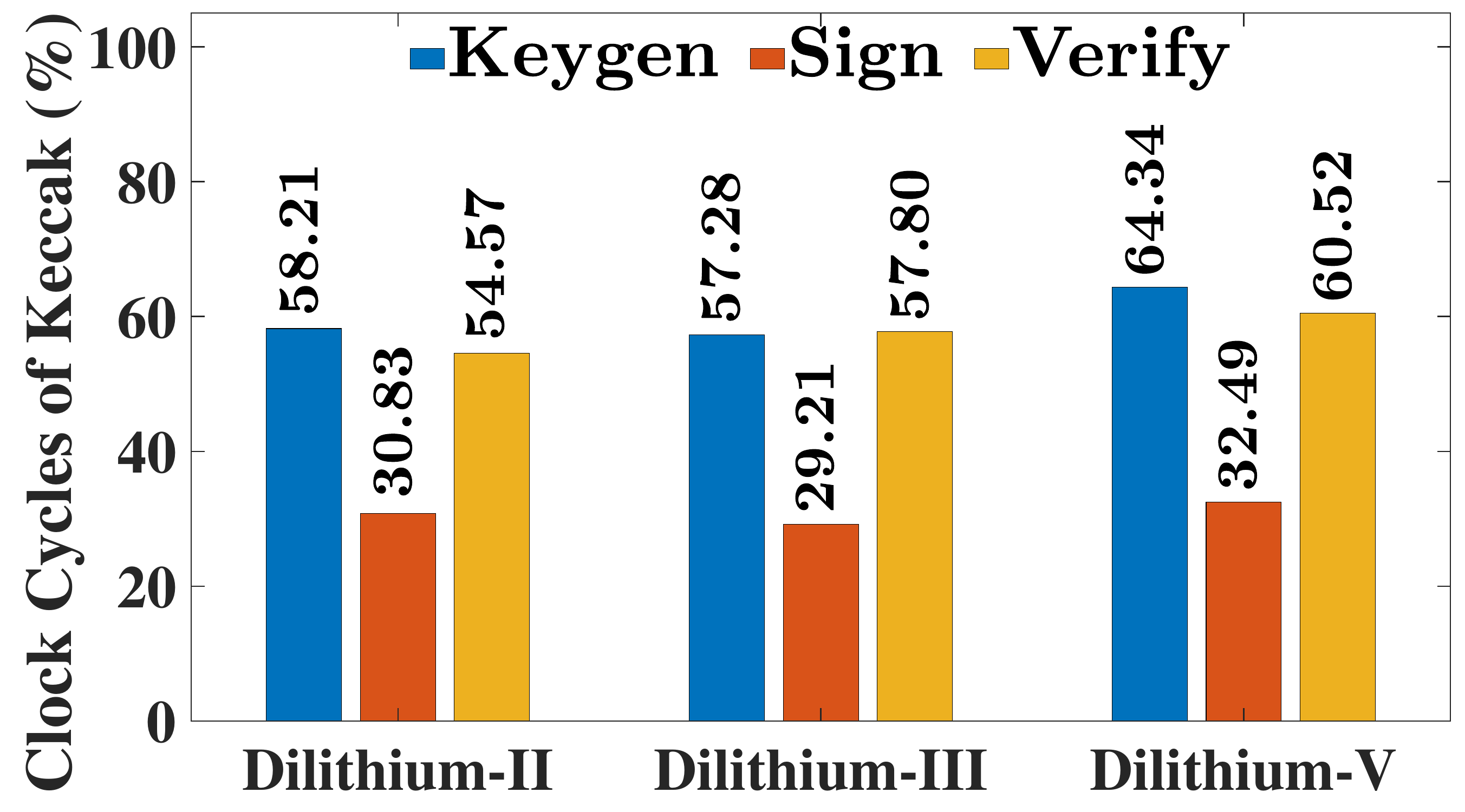}
        \caption{Dilithium Profiling Data}
        \label{fig:dt}
    \end{subfigure}

    \vspace{0.6em}

    \begin{subfigure}[t]{\linewidth}
        \centering
        \includegraphics[width=\linewidth]{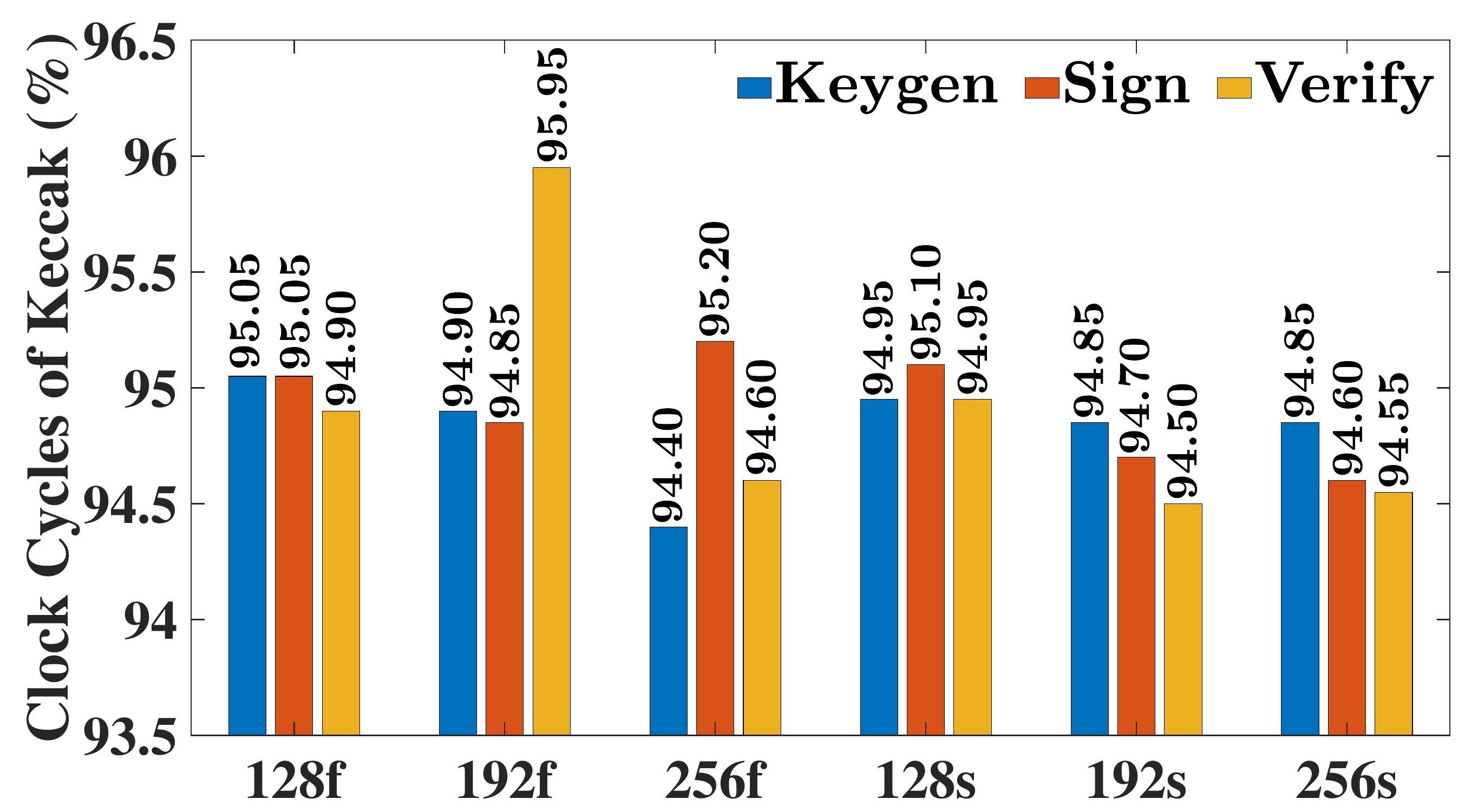}
        \caption{SPHINCS+ Profiling Data}
        \label{fig:splus}
    \end{subfigure}

    \caption{Percentage of Clock Cycles consumed by all modes of SHA-3 and SHAKE in (a) Kyber, (b) Dilithium and (c) SPHINCS+ with the SHAKE256 hash instantiation}
    \label{fig:pqc_integration}
    \vspace{-0.4cm}
\end{figure}

Following their widespread adoption for next-generation secure embedded platforms, it is important to investigate low-power and high-performance implementations of these algorithms for resource-constrained applications. A detailed survey of these algorithms highlights cryptographic hash functions, especially Keccak-based Secure Hashing Algorithm-3 (SHA-3) \cite{fips202}, as a predominant contributor to their computational latency. This observation is supported by profiling results obtained from reference software implementations of the standardized algorithms on an Intel Xeon Gold CPU, as demonstrated in Fig. \ref{fig:pqc_integration}. We note from Fig. \ref{fig:kyber} that across all security levels of Kyber, on average, more than 40\% of the total clock cycles in the key generation (Keygen) step are spent on SHA-3 computations, more than 35\% in the encapsulation (Encaps) step, and over 30\% in decapsulation (Decaps). Similarly, for Dilithium, as shown in Fig. \ref{fig:dt}, hashing accounts for more than 50\% of the computation in Keygen and signature verification (Verify), and around 30\% during signature generation (Sign). For the hash-based SPHINCS+ scheme using the SHAKE256 instantiation, Fig. \ref{fig:splus} shows that approximately 95\% of the total execution cycles are consumed by SHAKE256. 

These results clearly indicate that hashing operations dominate the computational workload in PQC algorithms and can become a key performance and energy bottleneck in practical implementations. Consequently, optimizing SHA-3 primitives is critical for improving the overall efficiency of PQC systems. This underscores the need for dedicated, energy-efficient hardware architectures for Keccak-based hashing, particularly for deployment in battery-operated, resource-constrained devices.

The remainder of this paper is organized as follows. 
Section~\ref{sec II} provides background on the SHA-3 algorithm and reviews existing hardware implementations. 
Section~\ref{sec III} presents the proposed hash architecture, including the top-level design, SHA-3 core, and PQC-oriented control logic. 
Section~\ref{sec IV} evaluates the performance of the proposed design and compares it with state-of-the-art implementations. 
Finally, Section~\ref{sec V} concludes the paper and discusses future directions.




    




\section{Background and Related Works} \label{sec II}

\subsection{Overview of SHA-3 Algorithm} \label{sec II A}

\begin{figure}
    \centering
    \includegraphics[width=\linewidth]{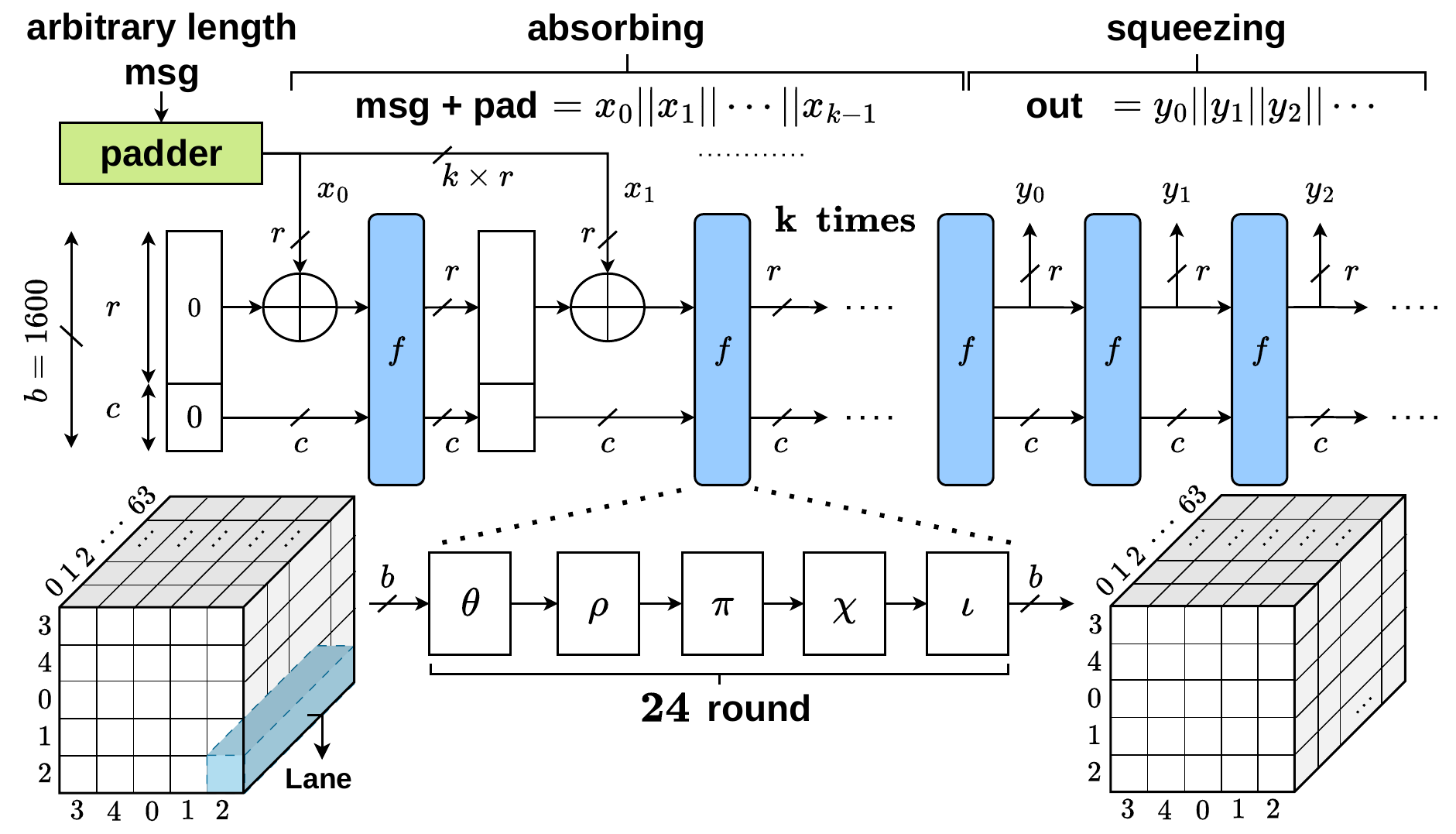}
    \caption{Sponge Construction of Keccak Algorithm}
    \label{fig:keccak_block}
    \vspace{-0.4cm}
\end{figure}

SHA-3 is a NIST-standardized cryptographic hash function based on the Keccak algorithm. Unlike earlier hash functions such as SHA-1 \cite{sha1} and SHA-2 \cite{sha2}, which rely on iterative compression, SHA-3 employs a sponge construction that supports both fixed- and variable-length outputs. As shown in Fig.~\ref{fig:keccak_block}, the sponge operates in two phases: absorb and squeeze. In the absorb phase, the padded input message is divided into blocks and sequentially XORed into the rate portion of the internal state, followed by the Keccak-$f$ permutation to ensure diffusion and nonlinearity. After all blocks are processed, the squeeze phase extracts the output, with additional permutations applied if more bits are required. The internal state is 1600 bits, arranged as a $5 \times 5$ array of 64-bit lanes, where the capacity determines security and the rate determines throughput. The core operation, Keccak-$f[1600]$, consists of 24 rounds of $\theta$, $\rho$, $\pi$, $\chi$, and $\iota$ transformations, providing diffusion, rotation, permutation, nonlinearity, and symmetry breaking. SHA-3 supports multiple output sizes, such as SHA-3-256, SHA-3-512, as well as eXtendable-Output Functions (XOFs) such as SHAKE128 and SHAKE256, making it suitable for modern cryptographic systems, particularly PQC applications.

\subsection{Related Work} \label{sec II B}

Existing PQC hardware implementations on ASICs and FPGAs consistently identify \mbox{SHA-3} as a key accelerator due to its significant impact on area, power, and latency \cite{[6],[7],[8],[9]}. However, most reported SHA-3 implementations are FPGA-oriented \cite{[6]}, \cite{[7]}, \cite{[10],[11],[12],[13]}, emphasizing flexibility and rapid prototyping. In contrast, relatively few works target ASIC-optimized SHA-3 architectures or unified ASIC/FPGA realizations for PQC applications \cite{[8]}, \cite{[9]} , \cite{[14],[15],[16],[17],[18]}. First, several works employ a standard Keccak-f[1600] permutation core with hardware-managed padding, absorb, and squeeze logic implemented in wrapper control, enabling standalone hash operation without processor-assisted preprocessing. Imran \emph{et al.} \cite{[8]}  and Ghosh \emph{et al.} \cite{[18]} adopt this approach for the lattice-based Saber KEM, while Zhu \emph{et al.} \cite{[15]} integrate a similar standalone Keccak engine within a multi-scheme PQC processor supporting all SHA-3 primitives. Second, some implementations tightly configure the SHA-3 engine around a specific PQC algorithm. Li \emph{et al.} \cite{[16]} integrate a hardware-accelerated SHA-3 module within a CRYSTALS-Kyber processor, where absorb and multi-squeeze operations are fully hardware-controlled but architecturally specialized for Kyber. Third, Xiong \emph{et al.} \cite{[17]} explore architectural optimizations within the permutation core, proposing a folded Keccak design with round rescheduling and memory-level optimizations that support all SHA-3 primitives.

Overall, existing designs either do not clearly detail the handling of extended squeezing required by XOF-based samplers in PQC algorithms or restrict support to a subset of SHA-3 primitives. Moreover, most works retain generic hash architectures without PQC-aware configurability for absorb and multi-squeeze operations. Additionally, the stringent area and frequency constraints of ASIC-based PQC accelerators motivate the development of more resource-efficient, application-aware SHA-3 designs.

\section{Proposed Architecture} \label{sec III}

Here, we present the overall hardware architecture of the proposed hash module and provide a detailed discussion of its constituent components, key design choices, and architectural features that optimize and tailor the design for PQC applications. The characteristics of the supported hash schemes, including the digest size (d), capacity (c), rate (r), and message size (m), are summarised in Table \ref{tab:SHA-3_Supported}.

\begin{table}[]
\centering
\caption{Characteristics of Supported SHA-3 and SHA-3-XOFs Algorithms}
\label{tab:SHA-3_Supported}
\resizebox{\columnwidth}{!}{%
\begin{tabular}{ccccc}
\hline
\multicolumn{1}{|c|}{\textbf{Algorithm}} &
  \multicolumn{1}{c|}{\textbf{Digest (d)}} &
  \multicolumn{1}{c|}{\textbf{Capacity (c = 2d)}} &
  \multicolumn{1}{c|}{\textbf{Rate (r = 1600 - c)}} &
  \multicolumn{1}{c|}{\textbf{Message Length (m)}} \\ \hline
\multicolumn{1}{|c|}{SHA-3-224}  & \multicolumn{1}{c|}{224}      & \multicolumn{1}{c|}{448}  & \multicolumn{1}{c|}{1152} & \multicolumn{1}{c|}{Variable} \\ \hline
\multicolumn{1}{|c|}{SHA-3-256}  & \multicolumn{1}{c|}{256}      & \multicolumn{1}{c|}{512}  & \multicolumn{1}{c|}{1088} & \multicolumn{1}{c|}{Variable} \\ \hline
\multicolumn{1}{|c|}{SHA-3-384}  & \multicolumn{1}{c|}{384}      & \multicolumn{1}{c|}{768}  & \multicolumn{1}{c|}{832}  & \multicolumn{1}{c|}{Variable} \\ \hline
\multicolumn{1}{|c|}{SHA-3-512}  & \multicolumn{1}{c|}{512}      & \multicolumn{1}{c|}{1024} & \multicolumn{1}{c|}{576}  & \multicolumn{1}{c|}{Variable} \\ \hline
\multicolumn{1}{|c|}{SHAKE-128} & \multicolumn{1}{c|}{Variable} & \multicolumn{1}{c|}{256}  & \multicolumn{1}{c|}{1344} & \multicolumn{1}{c|}{Variable} \\ \hline
\multicolumn{1}{|c|}{SHAKE256}  & \multicolumn{1}{c|}{Variable} & \multicolumn{1}{c|}{512}  & \multicolumn{1}{c|}{1088} & \multicolumn{1}{c|}{Variable} \\ \hline

\end{tabular}%

}
\vspace{-10pt}
\end{table}

\subsection{Top-Level Architecture} \label{sec III A}

\begin{figure}
    \centering
    \includegraphics[width=\linewidth]{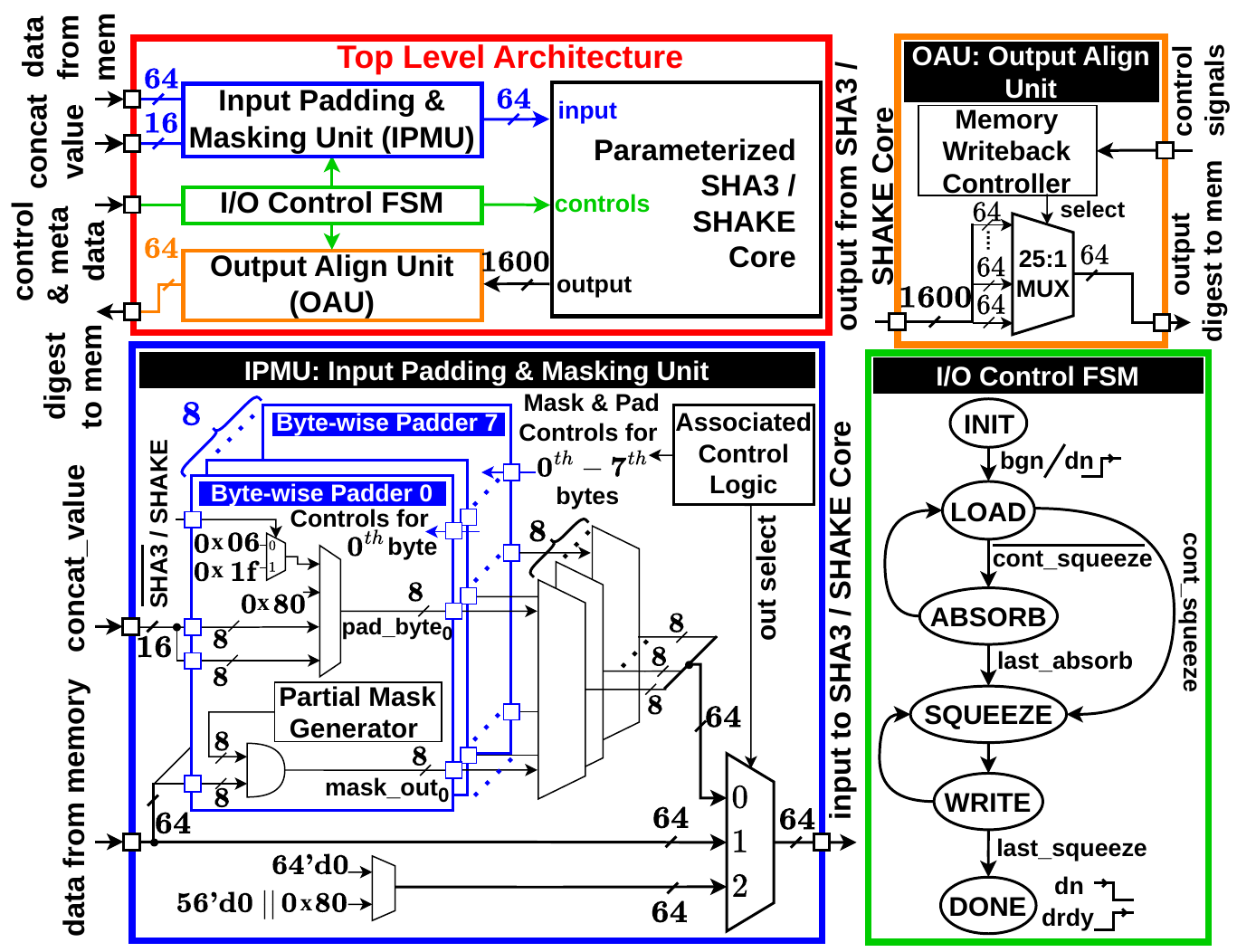}
    \caption{Top Level Architecture of the Proposed Accelerator}
    \label{fig:toplevel}
    \vspace{-0.4cm}
\end{figure}

The proposed hash architecture comprises four primary components: the SHA-3 core, the Input Padding and Masking Unit (IPMU), the Output Aligner (OA), and the FSM-based control logic. The complete top-level architecture is illustrated in Fig.~\ref{fig:toplevel}. The design operates on a 64-bit word interface for both input and output.
In this subsection, we describe the overall data flow and the interaction among the IPMU, OA, and FSM-based control logic. A comprehensive description of the SHA-3 core is provided separately in Section~\ref{SHA-3 Core}.

\subsubsection{Data Flow and FSM-Based Control Logic}

Fig.~\ref{fig:toplevel} illustrates the FSM governing the operation of the proposed hash module, consisting of six states: $S_{\mathrm{Init}}$, $S_{\mathrm{Load}}$, $S_{\mathrm{Absorb}}$, $S_{\mathrm{Squeeze}}$, $S_{\mathrm{Write}}$, and $S_{\mathrm{Done}}$. Upon assertion of the \textit{bgn} signal, input data is loaded in $S_{\mathrm{Load}}$ and processed by the IPMU before transitioning to $S_{\mathrm{Absorb}}$, where the Keccak-$f$ permutation is executed. Completion of the permutation is indicated by the \textit{done} signal, after which the controller checks the \textit{last\_absorb} flag to determine whether to continue absorption or proceed to the squeezing phase. In $S_{\mathrm{Squeeze}}$, output data is generated, and the FSM transitions to $S_{\mathrm{Write}}$, where the OA serializes the internal state into 64-bit output words. Intermediate squeezing produces rate-sized outputs, while the \textit{last\_squeeze} flag triggers full 1600-bit state output. The \textit{last\_absorb} and \textit{last\_squeeze} signals are derived from input parameters such as message length, output length, and selected mode. Finally, the FSM enters $S_{\mathrm{Done}}$, where \textit{drdy} is asserted and \textit{dn} is deasserted, indicating valid output and readiness for the next operation.

\subsubsection{Input Padding and Masking Unit (IPMU)}

The architecture of the IPMU is illustrated in Fig.~\ref{fig:toplevel}. Its primary function is to transform an incoming message of length $m$ into a padded bitstream compliant with the NIST-defined Keccak multi-rate padding rule, ensuring that the final message length is an integral multiple of the rate $r$. For byte-aligned inputs, the padded message $M$ is constructed as follows :



\[
\begin{gathered}
M = m \parallel \textit{suffix} \parallel \texttt{0x00} \ldots \parallel \texttt{0x80} 
\end{gathered}
\]
Here, the suffix value represents the domain separation; specifically, it is \texttt{0x06} for SHA-3 and \texttt{0x1F} for SHAKE, while the final \texttt{0x80} enforces termination of the padding rule.
\medskip
\noindent\textit{Micro-Architectural Implementation:}

At the hardware level, the IPMU generates the effective 64-bit input word for the SHA-3 core via a 3:1 multiplexer. The three candidate inputs are:
\begin{enumerate}
    \item The unmodified 64-bit message word,
    \item A zero word (used for intermediate padding) with optional insertion of \texttt{0x80},
    \item A padded word containing masked message bytes combined with the domain separation suffix.
\end{enumerate}

During the final message block, the last 64-bit word is masked to retain only valid bytes, while the remaining positions are filled with the domain separation suffix and zero padding. If this block corresponds to the final absorption round, the terminating \texttt{0x80} byte is inserted at a position determined by the control logic. This is implemented using byte-level multiplexing, with control logic generating the valid-byte mask and insertion positions.

\subsubsection{Output Aligner (OA)}

Following the squeezing phase, during the $S_{\mathrm{Write}}$ state, the 1600-bit internal state produced by the SHA-3 core is serialized into 64-bit output words. The OA extracts consecutive 64-bit slices from the state in a deterministic sequence, enabling one output word per clock cycle. The OA operates in a streaming manner without additional buffering, maintaining full throughput compatibility with the 64-bit system interface.

\subsection{SHA-3 Core}\label{SHA-3 Core} \label{sec III B}

\begin{figure}
    \centering
    \includegraphics[width=\linewidth]{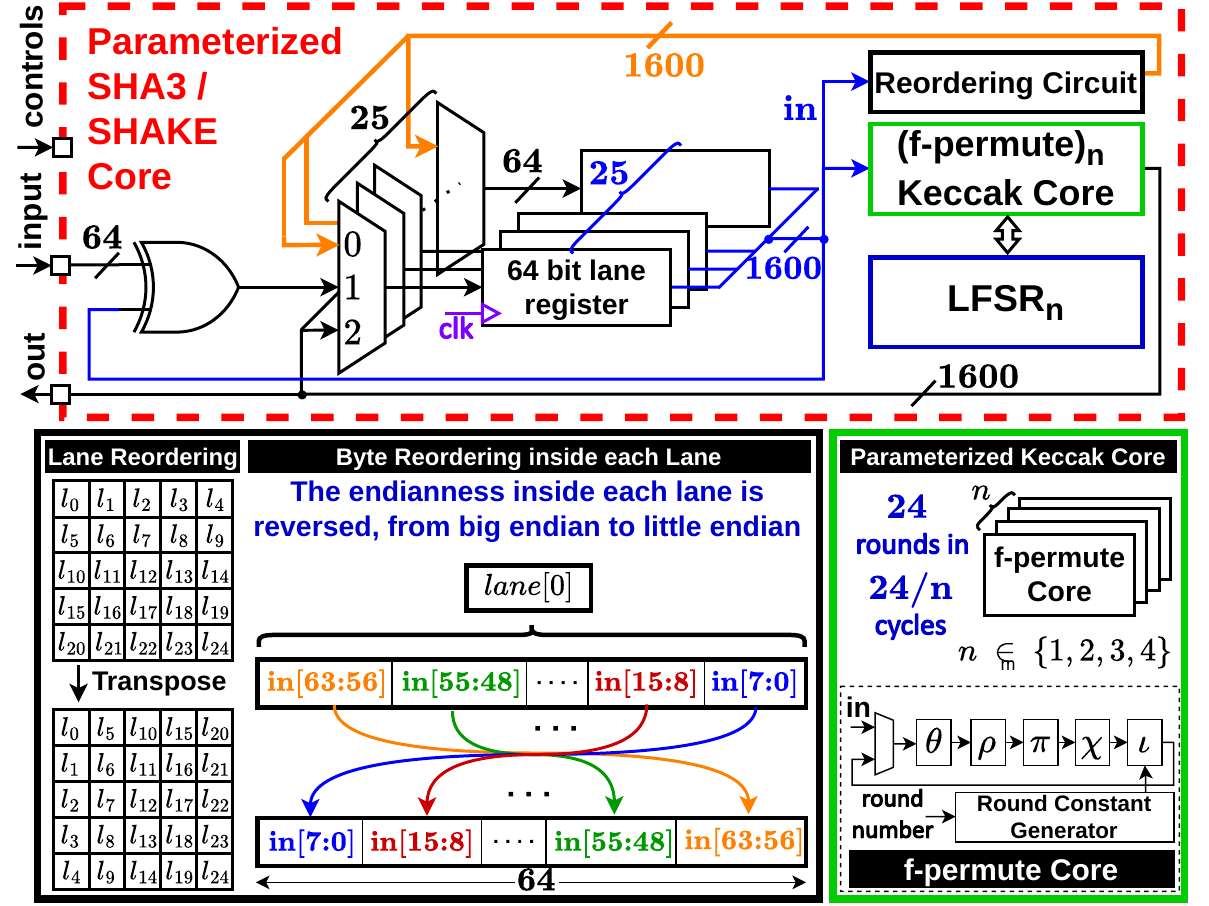}
    \caption{Micro-architecture of the proposed SHA-3 core}
    \label{fig:SHA-3_core}
    \vspace{-0.2cm}
\end{figure}

The SHA-3 core implements the Keccak $f$-permutation over a 1600-bit state. 
As shown in Fig.~\ref{fig:SHA-3_core}, it consists of three main components:
(i) the $(f$-Permute$)_n$ Keccak datapath,
(ii) an LFSR$_n$-based round controller, and
(iii) a byte re-ordering circuit.

\subsubsection{State Registers and Input Absorption}

The 1600-bit internal state is implemented using 25 64-bit lane registers. 
Every lane register is preceded by a 3:1 multiplexer, enabling controlled state updates.
During the $S_{\mathrm{Load}}$ state, a 64-bit word from the IPMU is XORed with the corresponding lane register. 
For the first absorption, the incoming data directly populates the state; for subsequent absorptions, it is XORed with the previously stored value, implementing the standard sponge absorption mechanism.
\subsubsection{Byte Re-Ordering Circuit}

The re-ordering circuit is a combinational block that performs byte-wise reversal within each 64-bit lane while preserving lane positions. 
This conversion between big-endian and little-endian representations ensures compatibility with the Keccak permutation datapath. All 25 lanes pass through the re-ordering circuit before entering the permutation block and again after permutation completion.

\subsubsection{$(f$-Permute$)_n$ Datapath}
This block implements the standard Keccak-$f$ round transformations as a combinational network connected in parallel to all 25 lanes. 
The same lane registers are reused across all permutation rounds. After absorption, or state reload in squeeze mode, the re-ordered state is stored in the lane registers for one cycle. 
The permutation then proceeds iteratively for $n$ rounds using the same registers. 
Upon completion, the output is again passed through the re-ordering circuit and stored back into the lane registers. The LFSR$_n$ module replaces a conventional counter for round control and is detailed in Section \ref{sec III D}.




\begin{figure}
    \centering
    \includegraphics[width=\linewidth]{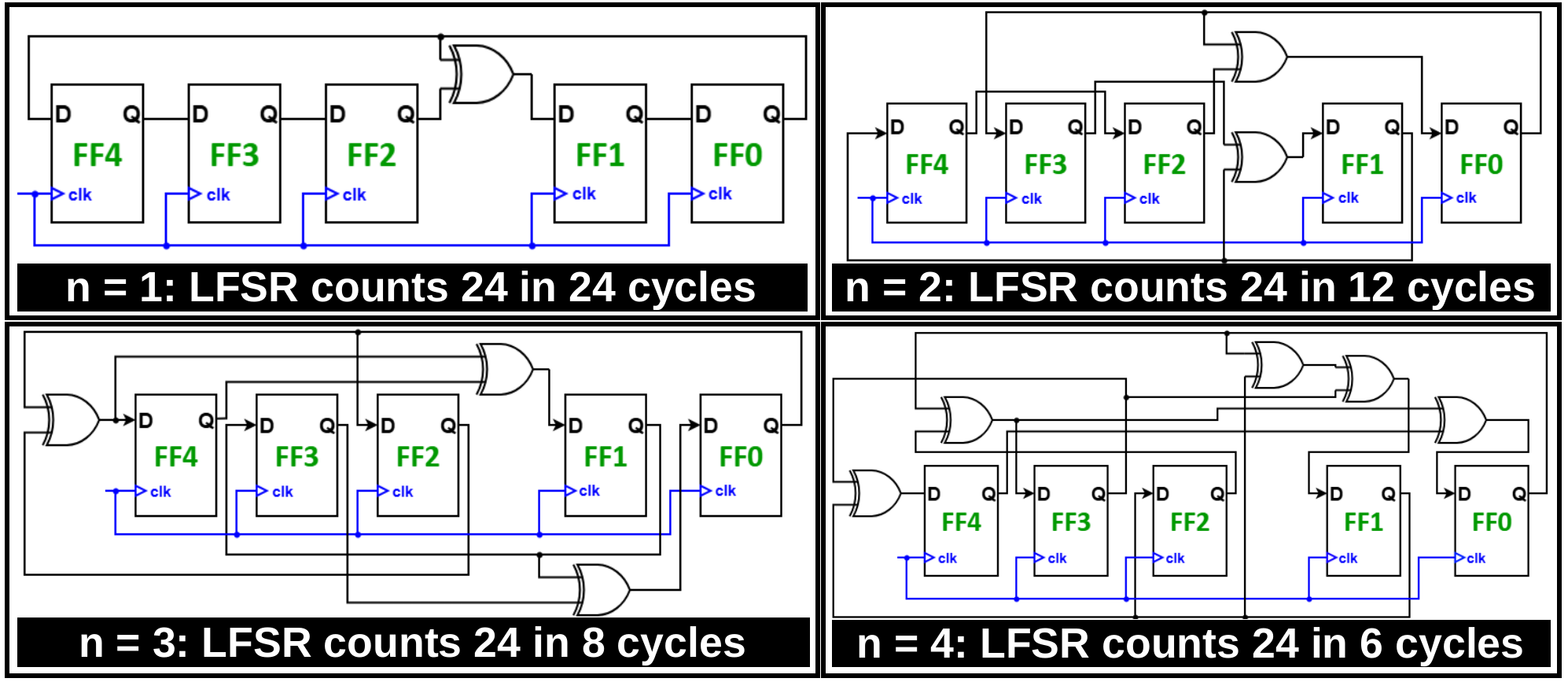}
    \caption{Micro-architecture of the LFSR-n core}
    \label{fig:lfsr}
    \vspace{-0.4cm}
\end{figure}

\begin{table*}[!t]
\caption{Hardware Comparison of the Four Proposed Keccak Permutation Configurations}
\label{tab:Configuration}
\resizebox{\textwidth}{!}{%
\begin{tabular*}{\textwidth}{|c|c|cc|cc|cc|cc|cc|}
\hline
{\color[HTML]{333333} }                                                                                       &                                                                                          & \multicolumn{2}{c|}{\textbf{Area ($mm^2$)}}                                                                                                                & \multicolumn{2}{c|}{\textbf{Power (mW)}}                                                                                                                  & \multicolumn{2}{c|}{\textbf{Max Frequency (MHz)}}                                                                                                             & \multicolumn{2}{c|}{\textbf{Throughput \textbf{(Gbps)}}}                                                                                                           & \multicolumn{2}{c|}{\textbf{Energy Efficiency$^{c}$\textbf{(pJ/bit)}}}                                                                                                     \\ \cline{3-12} 
\multirow{-2}{*}{{\color[HTML]{333333} \textbf{\begin{tabular}[c]{@{}c@{}}Rounds per\\ Clock (n)\end{tabular}}}} & \multirow{-2}{*}{\textbf{\begin{tabular}[c]{@{}c@{}}$f$-permute\\ Cycles (24/n)\end{tabular}}} & \multicolumn{1}{c|}{\textbf{\begin{tabular}[c]{@{}c@{}}With top \\ wrapper\end{tabular}}} & \textbf{\begin{tabular}[c]{@{}c@{}}Core\end{tabular}} & \multicolumn{1}{c|}{\textbf{\begin{tabular}[c]{@{}c@{}}With top\\ wrapper\end{tabular}}} & \textbf{\begin{tabular}[c]{@{}c@{}}Core\end{tabular}} & \multicolumn{1}{c|}{\textbf{\begin{tabular}[c]{@{}c@{}}With top\\ wrapper\end{tabular}}} & \textbf{\begin{tabular}[c]{@{}c@{}}Core\end{tabular}} & \multicolumn{1}{c|}{\textbf{\begin{tabular}[c]{@{}c@{}}With top\\ wrapper$^{a}$\end{tabular}}} & \textbf{\begin{tabular}[c]{@{}c@{}}Core$^{b}$\end{tabular}} & \multicolumn{1}{c|}{\textbf{\begin{tabular}[c]{@{}c@{}}With top\\ wrapper\end{tabular}}} & \textbf{\begin{tabular}[c]{@{}c@{}}Core\end{tabular}} \\ \hline
1                                                                                                             & 24                                                                                       & \multicolumn{1}{c|}{0.0488}                                                                 & 0.0407                                                       & \multicolumn{1}{c|}{4.463}                                                                 & 7.761                                                        & \multicolumn{1}{c|}{556.5}                                                                 & 796.2                                                        & \multicolumn{1}{c|}{11.42}                                                                     & 53.08                                                        & \multicolumn{1}{c|}{0.391}                                                                     & 0.146                                                        \\ \hline
2                                                                                                             & 12                                                                                       & \multicolumn{1}{c|}{0.0659}                                                                 & 0.0580                                                       & \multicolumn{1}{c|}{8.619}                                                                 & 11.739                                                       & \multicolumn{1}{c|}{545.3}                                                                 & 764.5                                                        & \multicolumn{1}{c|}{15.04}                                                                     & 101.93                                                       & \multicolumn{1}{c|}{0.573}                                                                     & 0.115                                                        \\ \hline
3                                                                                                             & 8                                                                                        & \multicolumn{1}{c|}{0.0834}                                                                 & 0.0754                                                       & \multicolumn{1}{c|}{12.267}                                                                & 15.274                                                       & \multicolumn{1}{c|}{535.6}                                                                 & 541.4                                                        & \multicolumn{1}{c|}{16.70}                                                                     & 108.28                                                       & \multicolumn{1}{c|}{0.735}                                                                     & 0.141                                                        \\ \hline
4                                                                                                             & 6                                                                                        & \multicolumn{1}{c|}{0.1007}                                                                 & 0.0927                                                       & \multicolumn{1}{c|}{15.907}                                                                & 18.907                                                       & \multicolumn{1}{c|}{414.2}                                                                 & 422.8                                                        & \multicolumn{1}{c|}{13.82}                                                                     & 112.75                                                       & \multicolumn{1}{c|}{1.150}                                                                     & 0.168                                                        \\ \hline
\end{tabular*}%
}

\begin{flushleft}
\footnotesize
a. Throughput with top wrapper $= r \times f / \mathrm{cc}$, where $r$ denotes input size, $f$ the operating frequency, and $\mathrm{cc}$ the total clock cycles. \\
b. Core Throughput $= W \times f / \mathrm{cc}$, where $W$ denotes internal state of 1600 bits, $f$ the operating frequency, and $\mathrm{cc}$ the total clock cycles. \\
c. Energy efficiency $= P / \text{Throughput}$, where $P$ denotes power consumption.
\end{flushleft}
\vspace{-0.4cm}
\end{table*}

\subsection{Control Logic for Post Quantum Applications}
\label{sec III C}

PQC schemes such as Kyber and Dilithium require extended squeezing operations due to rejection sampling and variable-length pseudo-randomness generation. To support this, the proposed architecture ensures that during the final squeezing round, the entire 1600-bit internal state is written out (Section \ref{sec III A}), thereby preserving the intermediate Keccak state. The \textit{cont\_squeeze} signal allows controlled continuation of the squeezing phase: when asserted, the controller reloads the stored 1600-bit state into the SHA-3 core over 25 clock cycles (64 bits per cycle) and directly transitions to $S_{\mathrm{Squeeze}}$ for further output generation. This eliminates redundant absorption phases and enables efficient state reuse tailored to PQC workloads. In addition, many PQC constructions require the concatenation of a small index value with a seed to generate distinct matrix elements, vectors, or polynomials. Typically, a 1–2-byte index is appended as a domain separator to produce independent outputs from the same seed. To avoid memory rearrangement or preprocessing overhead, the proposed architecture supports on-the-fly concatenation via \textit{concat\_value} and \textit{concat\_len}. The \textit{concat\_value} register stores up to two auxiliary bytes, while \textit{concat\_len} (2-bit) specifies the number of appended bytes. When enabled, the effective message to the padding logic is:
\[
m' = m \,\|\, \textit{concat\_value} \,\|\, \textit{suffix} \,\|\, 0 \ldots 0 \,\|\, \texttt{0x80}
\]
where the suffix corresponds to the domain separator of the selected hash mode. This mechanism enables dynamic domain separation without modifying the stored seed and integrates seamlessly with the IPMU padding process.

\subsection{Design Space Analysis}\label{sec III D}

\subsubsection{$f$-Permute ($n$-Round Configuration)}

To explore the throughput–area trade-off of the proposed architecture, the number of Keccak rounds executed per clock cycle is parameterized by $n$. 
Four design variants were implemented for $n = 1, 2, 3,$ and $4$, corresponding to 1, 2, 3, and 4 permutation rounds per cycle, respectively. Since the Keccak-$f$ permutation requires 24 rounds, the total number of clock cycles required to complete a permutation becomes $24/n$. 
Accordingly, the four configurations require 24, 12, 8, and 6 clock cycles, respectively. For each configuration, $n$ instances of the $(f\text{-Permute})$ round hardware are instantiated and connected sequentially within a single cycle. 
Thus, increasing $n$ improves throughput at the cost of additional combinational logic and area.

\subsubsection{LFSR-Based Round Control}

To match the varying round-per-cycle configurations, four corresponding LFSR-based controllers were designed, as depicted in Fig. \ref{fig:lfsr}. 
All LFSRs are initialized with the seed value $5'b11111$. 
For the baseline case ($n = 1$), the LFSR transitions through its state sequence and reaches the predefined terminal state exactly after 24 clock cycles, upon which the \textit{done} signal is asserted, indicating completion of all 24 permutation rounds and enabling proper capture of the final state.

For higher values of $n$, modified LFSR structures, as shown in Fig. \ref{fig:lfsr}, are employed to effectively skip intermediate states in the sequence. 
This state-skipping mechanism reduces the number of clock cycles required to reach the terminal state, ensuring that the \textit{done} signal is asserted after $24/n$ cycles while maintaining correct round alignment with the permutation datapath.

\section{Performance Evaluation} \label{sec IV}

\subsection{Speed-up over Software} \label{sec IV A}

\begin{figure}
    \centering
\includegraphics[width=\linewidth]{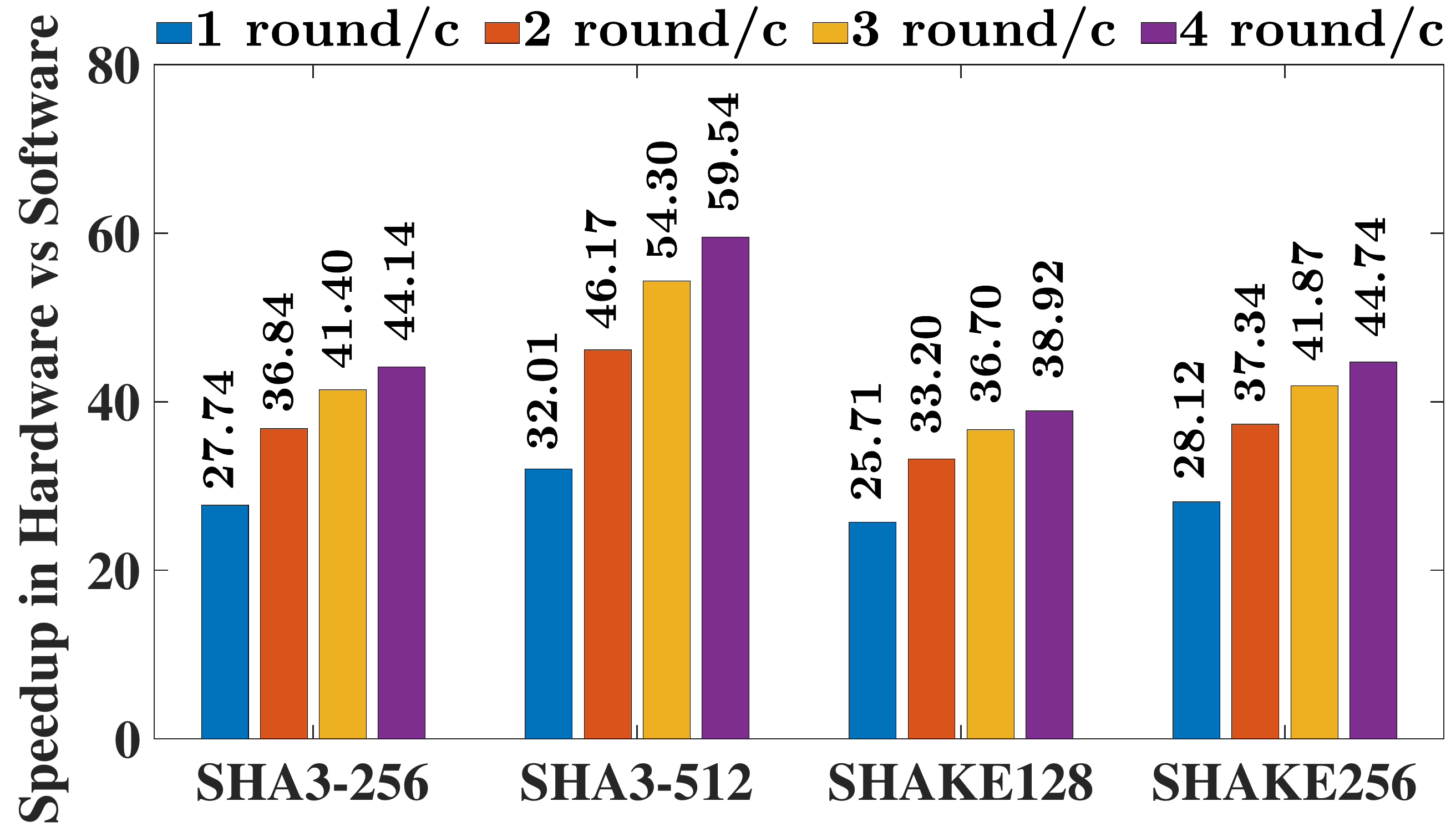}
    \caption{Average Speed-up of proposed HW accelerator over SW simulations}
    \label{fig:speed_up}
    \vspace{-0.4cm}
\end{figure}

The performance improvement over software is evaluated by comparing the total execution latency of hardware and software implementations, including preprocessing overheads such as padding and data handling. Speed-up is defined as the ratio of software to hardware execution time. Fig.~\ref{fig:speed_up} shows the average speed-ups for four Keccak modes, SHA-3-256, SHA-3-512, SHAKE128, and SHAKE256, across four hardware configurations, averaged over 40 input–output test cases, compared against software simulations executed on a high-performance Intel Xeon Gold 6348 processor featuring 56 physical cores. The results demonstrate significant acceleration across all modes, with speed-ups ranging from $25.71\times$ to $59.54\times$, highlighting the effectiveness of the proposed architecture for PQC applications.

\subsection{Keccak Design Comparison} \label{sec IV B}

The proposed SHA-3 architecture was synthesized in TSMC 65nm CMOS standard-cell technology. Table~\ref{tab:Configuration} summarizes the characteristics of four design configurations, parameterized by the number of $f$-permute rounds executed per cycle ($n$). Results are reported for both the standalone SHA-3/SHAKE core and the core integrated with the top-level input/output control and padding wrapper. As mentioned in the previous subsection, all performance metrics are averaged across 40 benchmark configurations spanning multiple input and output sizes across the four Keccak modes. Increasing $n$ reduces permutation latency and improves throughput by executing multiple rounds per cycle. However, this comes at the cost of increased combinational logic due to replication of permutation-round blocks, leading to higher area and power consumption. Across the four configurations, the silicon area ranges from 0.0488$\,mm^2$ to 0.1007$\,mm^2$ (33.9 to $69.4$\,kGE), while power consumption increases from 4.46$\,mW$ to 15.9$\,mW$. The maximum operating frequency varies from $556.5\,\mathrm{MHz}$ to 414.2$\,\mathrm{MHz}$ as $n$ increases, due to longer critical paths introduced by chaining multiple rounds within a single clock cycle. Nevertheless, all configurations operate above 400\,MHz, demonstrating the scalability and high-performance capability of the proposed architecture.

\subsection{Comparison with State-of-the-Art} \label{sec IV C}


Table~\ref{tab:SOT} compares the proposed architecture with several representative implementations of SHA-3 hardware reported in the literature. The most compact configuration ($n=1$) occupies $0.0488\,mm^2$, achieving approximately 38\% smaller area than the smallest previously reported implementation. Across the four configurations, the proposed design achieves an area reduction of 44-73\% compared to the implementation in \cite{[15]} and a reduction of 71-86\% compared to \cite{[14]}.

Furthermore, the proposed architecture demonstrates higher operating frequencies. The synthesized designs operate between $414\,\mathrm{MHz}$ and $556\,\mathrm{MHz}$, which corresponds to 32--78\% higher frequency than \cite{[14]} and 169--262\% higher frequency than \cite{[15]}. Notably, \cite{[15]} achieves a high reported throughput of 246 Gbps using four Keccak cores with two $f$-permutations per cycle. In contrast, even the lowest-throughput configuration ($n=1$) of the proposed design achieves a 2.5$\times$ improvement over \cite{[14]}. These results demonstrate that the proposed configurable permutation architecture provides an effective trade-off between performance and hardware cost, making it suitable for high-performance PQC accelerators.

\begin{table*}[t]
\centering
\caption{Comparison with State-of-the-Art SHA-3 Hardware Implementations}
\label{tab:SOT}

\renewcommand{\arraystretch}{1.4}

\begin{tabular*}{\textwidth}{ @{\extracolsep{\fill}} |>{\centering\arraybackslash}m{2.5cm} |>{\centering\arraybackslash}m{2.2cm} |>{\centering\arraybackslash}m{2.2cm} |>{\centering\arraybackslash}m{2.2cm} |>{\centering\arraybackslash}m{2.2cm} |>{\centering\arraybackslash}m{2.2cm} |>{\centering\arraybackslash}m{2.3cm}|}
\hline

\textbf{Venue} &
\textbf{\begin{tabular}[c]{@{}c@{}}TCAS-II'24 \cite{[8]}\end{tabular}} &
\textbf{\begin{tabular}[c]{@{}c@{}}Prime'23 \cite{[14]}\end{tabular}} &
\textbf{\begin{tabular}[c]{@{}c@{}}JSSC'25 \cite{[15]} \end{tabular}} &
\textbf{\begin{tabular}[c]{@{}c@{}}ESSERC'24 \cite{[16]}\end{tabular}} &
\textbf{\begin{tabular}[c]{@{}c@{}}JSSC'23 \cite{[18]}\end{tabular}} &
\textbf{\begin{tabular}[c]{@{}c@{}}This Work\end{tabular}} \\
\hline

\textbf{Algorithms Supported} &
\begin{tabular}[c]{@{}c@{}}SHA-3-256/512 \\ SHAKE128\end{tabular} &
\begin{tabular}[c]{@{}c@{}}SHA-3-256/512 \\ SHAKE128/256\end{tabular} &
\begin{tabular}[c]{@{}c@{}}SHA-3-256/384/512 \\ SHAKE128/256\end{tabular} &
\begin{tabular}[c]{@{}c@{}}SHA-3 \\ (general)\end{tabular} &
\begin{tabular}[c]{@{}c@{}}SHA-3 \\ (all modes)\end{tabular} &
\textbf{\begin{tabular}[c]{@{}c@{}}SHA-3 \\ (all modes)\end{tabular}} \\
\hline

\textbf{Tech (nm)} &
40 & 65 & 28 & 40 & 65 & \textbf{65} \\
\hline

\textbf{$f$-Permute blocks} &
1 / 2 & 1 & 8 & 1 & 1 & \textbf{1 / 2 / 3 / 4} \\
\hline

\multirow{2}{*}{\textbf{\begin{tabular}[c]{@{}c@{}}Area \\ (mm$^2$ / KGE$^{1}$)\end{tabular}}} &
0.079 / 0.115 & 0.340 & 0.18 & 0.11 & 0.09 & \textbf{0.0488 / 0.0659 / 0.0834 / 0.1000} \\
\cline{2-7}
& -- & -- & -- & -- & -- & \textbf{33.9 / 45.7 / 57.9 / 69.4} \\
\hline

\textbf{Freq. (MHz)} &
-- & 312.5 & 153.75 & -- & -- & \textbf{556.5 / 545.3 / 535.6 / 414.2} \\
\hline

\textbf{Power (mW)} &
-- & -- & -- & 0.273 & 0.334 & \textbf{4.463 / 8.619 / 12.267 / 15.907} \\
\hline

\textbf{Throughput (Gbps$^{2}$)} &
-- & 20.83 & 246 & -- & -- & \textbf{53.08 / 101.93 / 108.28 / 112.75} \\
\hline

\end{tabular*}

\begin{flushleft}
\footnotesize 1. Kilo Gate Equivalents (KGE) calculated assuming a 2-input NAND gate area of 1.44 $\mu m^2$ in 65nm technology. \\
\footnotesize 2. Core Throughput $= W \times f / \mathrm{cc}$, where $W$ denotes the 1600-bit internal state, $f$ is the operating frequency, and $\mathrm{cc}$ is the total clock cycles. If the core throughput is not explicitly reported, it is derived using this formulation.
\vspace{-0.5cm}
\end{flushleft}
\vspace{-0.2cm}

\end{table*}

\section{Conclusion and Future Scope}\label{sec V}

This paper presents the design of a parameterized Keccak-based SHA-3/SHAKE accelerator in 65nm CMOS technology. 
Across different configurations, the design achieves operating frequencies ranging from 414.2 MHz to 556.5 MHz, while occupying silicon area between 0.0488 mm² and 0.1007 mm². The proposed accelerator demonstrates significant performance gains over software implementations, achieving speed-ups ranging from 25.71$\times$ in the lowest-performing configuration to 59.54$\times$ in the highest-performing configuration. Compared to existing state-of-the-art designs, the proposed implementation offers improved energy efficiency while retaining flexibility in architectural choices between high-throughput and low-power configurations. In addition, a dedicated control path is incorporated to support the requirements of modern PQC applications. The design also supports seamless integration with external memory through a generalized 64-bit input/output interface, making it suitable for a wide range of system-level deployments.

Future work includes integrating the proposed architecture into a SW/HW PQC accelerator framework, where primitives such as SHA3-hashing and unified NTT/INTT modules are co-optimized to enable high-throughput and energy-efficient post-quantum cryptographic processing.

{\small
\printbibliography
}

\end{document}